\documentclass[
  aps,
  prl,
  reprint,
  superscriptaddress,
  nofootinbib,
  longbibliography
]{revtex4-2}
\usepackage{tikz}
\usetikzlibrary{arrows.meta,decorations.pathreplacing}
\definecolor{inkblue}{HTML}{1E5276}
\definecolor{teal}{HTML}{006B66}
\definecolor{umber}{HTML}{8A481E}

\usepackage{braket}
\usepackage[T1]{fontenc}
\usepackage[utf8]{inputenc}
\usepackage{lmodern}
\usepackage{amsmath,amssymb,mathtools}
\usepackage{microtype}
\usepackage[colorlinks=true,allcolors=blue]{hyperref}
\usepackage{dsfont}
\usepackage{amsthm}
\usepackage[colorlinks=true,allcolors=blue]{hyperref}
\usepackage{bm}
\usepackage{enumitem}
\usepackage{xcolor}

\newtheorem{theorem}{Theorem}

\newtheorem{lemma}[theorem]{Lemma}
\newtheorem{corollary}[theorem]{Corollary}

\newcommand{\EC}{E_{\mathrm C}}

\newcommand{\tn}[1]{\lVert #1\rVert_1}
\newcommand{\Tr}{\operatorname{Tr}}

\newcommand{\LOCC}{\mathrm{LOCC}}

\newcommand{\one}{\mathds{1}}
\newcommand{\Sym}{\operatorname{Sym}}
\newcommand{\seq}{\boldsymbol{\omega}}

\newcommand{\ketbra}[2]{\ket{#1}\!\bra{#2}}

\begin{document}

\title{Correlations do not decrease entanglement cost}

\author{Nikolai Wyderka}
\email{wyderka@hhu.de}
\author{Raphael Brinster}
\author{Hermann Kampermann}
\author{Dagmar Bruß}
\author{Tulja Varun Kondra}
\affiliation{Institut für Theoretische Physik III, Heinrich-Heine-Universität Düsseldorf, Universitätsstraße 1, 40225 Düsseldorf, Germany}
\date{\today}

\begin{abstract}
Can one save Bell pairs in the preparation of many copies of a mixed
state $\rho$ via local operations and classical communication by allowing for correlations between the copies? We answer this question in the negative: entanglement cost remains unchanged even if one only requires convergence of single-site marginals in an entanglement dilution protocol. More generally, among
all states with given pair marginals, the tensor product of the marginals minimizes the entanglement cost. As a consequence, the marginal and
the correlated catalytic entanglement cost both equal the usual entanglement cost, and the same holds for the minimum cost of preparing almost independent
and identically distributed states. We further prove that at any rate
below the cost, the fidelity with the target state vanishes
exponentially in the number of copies, establishing an exponential strong converse for all quantum states.
\end{abstract}

\maketitle

\section{Introduction}
\label{sec:introduction}

Quantum entanglement is one of the most prominent feature of quantum mechanics that drives many of the advantages of quantum technologies over their classical counterparts \cite{horodecki2009entanglement,jozsa2003role}. One of the most prominent measure of entanglement is the entanglement cost $E_C$: for a given bipartite target state $\rho$ that is to be shared between two distant parties Alice and Bob, it is defined as the most efficient asymptotic conversion (in terms of local operations and classical communication, LOCC) of a source of Bell pairs, to as many copies of $\rho$ as possible. 

For pure states, the
entanglement cost equals the von Neumann entropy of either reduced
state~\cite{bbps}. For mixed states, it equals the regularized
entanglement of formation~\cite{bdsw,hht}. To obtain this quantity,
one minimizes the average pure-state entanglement over all
decompositions of $\rho^{\otimes N}$, divides by $N$ and takes
the limit $N\to\infty$.

\begin{figure}
    \centering
    \includegraphics[width=1.0\linewidth]{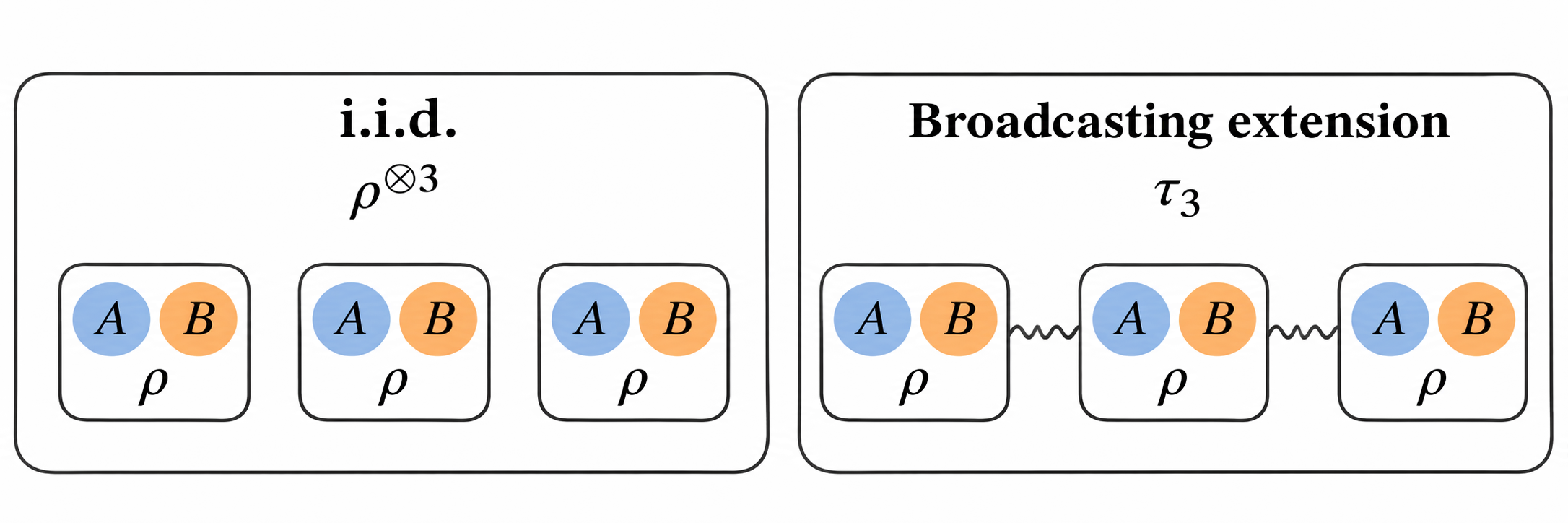}
    \caption{Independent copies \(\rho^{\otimes 3}\) versus a broadcasting extension \(\tau_3\). Wavy lines indicate possible correlations between sites, while all bipartite marginals remain identical, \((\tau_3)_{A_iB_i}=\rho\).}
    \label{fig:iid_broadcast}
\end{figure}

The requirement that the protocol yields states converging to many copies of $\rho$, also known as i.i.d (independent and identically distributed) is very restrictive and, in many cases, stronger than needed for realistic applications: oftentimes, it is perfectly fine for the copies to share some form of correlation, yielding what is known as almost i.i.d. For instance, Alice and Bob may receive a state of $N$ sites whose single site marginals are close to $\rho$ (see figure \ref{fig:iid_broadcast} for a schematic illustration). This so-called marginal entanglement cost $E_C^{\rm m}$ asks for a simpler task and thus lower-bounds the usual cost \cite{gks,Ferrari_2022,ao2026equivalence}. Furthermore, it is known to yield the optimal rate if, in addition to a source of Bell pairs, the parties share a catalytic state that they can exploit to improve their conversion protocol, given that they return it after completion.

It is only natural to suspect that this simpler task yields strictly better, i.e., smaller cost for some states $\rho$, and in the non-asymptotic (finite $n$) case, this is true: The two-copy state
\begin{align}\label{eq:exchange}
    \tau_2 = \frac12(\Phi_2 \otimes \ketbra{22}{22}+\ketbra{22}{22}\otimes \Phi_2),
\end{align}
where $\Phi_2 = \ketbra{\Phi_2}{\Phi_2}$, $\ket{\Phi_2} = (\ket{00}+\ket{11})/\sqrt{2}$ has single-site marginals $\rho_* = (\Phi_2 + \ketbra{22}{22})/2$ and can be prepared from a single Bell pair, whereas the tensor product $\rho \otimes \rho$ requires two\footnote{If Alice and Bob perform both the measurement $(\ketbra{2}{2}, \one - \ketbra{2}{2})$, they receive with probability $1/4$ two shared Bell pairs, which is impossible when starting with a single Bell pair~\cite{schmidt}}. 
Similarly, for exact
preparation, a catalyst is known to be able to reduce the asymptotic entanglement
cost~\cite{ganardi}.

The above example of  requiring single-site marginals to approach $\rho$ is the weakest form of a collection of different ways to relax the i.i.d.~scenario to almost~i.i.d.~\cite{renner2007symmetry,msr,gdl,weak,girardi2026robust,datta,mr}, and raises the question: does a relaxation from i.i.d. to some notion of almost i.i.d.~allow for a cheaper preparation, even in the limit of many copies and vanishing error?

In this work, we answer this question negatively: allowing for arbitrary correlations between the pairs cannot reduce the entanglement cost. Our main result is a broadcasting inequality. If all $m$ pair marginals of a state
$\tau_m$ equal $\rho$, then $E_C(\tau_m)\ge mE_C(\rho)$.
It follows that neither correlated catalysis nor any of the
considered relaxations of the i.i.d.~assumption reduces the cost.

Interestingly, the broadcasting inequality has even stronger implications. If Alice and Bob use fewer Bell pairs than required by
the entanglement cost, it follows that the fidelity with the i.i.d.~target goes down to zero exponential for any target state $\rho$. This property is known as exponential strong converse. In the regime of LOCC operations, this property was only known to hold for some target states~\cite{vidal2000approximate,bdpure,gu2026finite}.

\section{Broadcasting inequality}

\begin{figure}[t]
\centering
\begin{tikzpicture}[
  x=\columnwidth, y=1pt,
  font=\sffamily\footnotesize,
  result/.style={
    draw=black!44, fill=black!3, line width=.45pt, rounded corners=1.5pt,
    text width=.40\columnwidth, minimum height=27pt,
    inner xsep=3pt, inner ysep=3pt, align=center
  },
  broadcasting/.style={
    result, draw=inkblue!80, fill=inkblue!11, text width=.60\columnwidth
  },
  cost/.style={result, draw=inkblue!62, fill=inkblue!5},
  converse/.style={result, draw=teal!65, fill=teal!6},
  narrow/.style={text width=.28\columnwidth, minimum height=35pt},
  link/.style={draw=black!64, line width=.55pt, rounded corners=1pt},
  uses/.style={link, -{Stealth[length=3.7pt,width=3.8pt]}, shorten >=1pt}
]
\node[result] (continuity) at (.25,0)
    {Quasi-continuity\\Lemma~\ref{lem:qcont}};
  \node[result] (definetti) at (.75,0)
    {Quasi-de Finetti\\Lemma~\ref{lem:qdefinetti}};
  \node[broadcasting] (broadcast) at (.50,-43)
    {\textbf{Broadcasting inequality}\\Thm.~\ref{thm:broadcasting}};

  \node[cost, text width=.60\columnwidth] (mixed) at (.50,-81)
    {Different marginal inequality\\Cor.~\ref{cor:diffmarg}};
  \node[cost,narrow] (marginal) at (.16,-127)
    {Catalytic\\entanglement cost\\Cor.~\ref{cor:catalysis}};
  \node[cost,narrow] (almostcost) at (.50,-127)
    {Almost i.i.d.\\entanglement cost\\Cor.~\ref{cor:almostiid}};
  \node[converse,narrow] (exponential) at (.84,-127)
    {Exponential\\strong converse\\Thm.~\ref{thm:sc}};

  \coordinate (join) at (.50,-21);
  \draw[link] (continuity.south) |- (join) -| (definetti.south);
  \draw[uses] (join) -- (broadcast.north);

  \draw[uses] (broadcast.south) -- (mixed.north);
  \coordinate (split) at (.50,-102);
  \draw[link] (mixed.south) -- (split);
  \draw[uses] (split) -| (marginal.north);
  \draw[uses] (split) -- (almostcost.north);
  \draw[uses] (split) -| (exponential.north);
\end{tikzpicture}
\caption{\label{fig:proof-dependencies}Proof dependencies among the
main results.}
\end{figure}
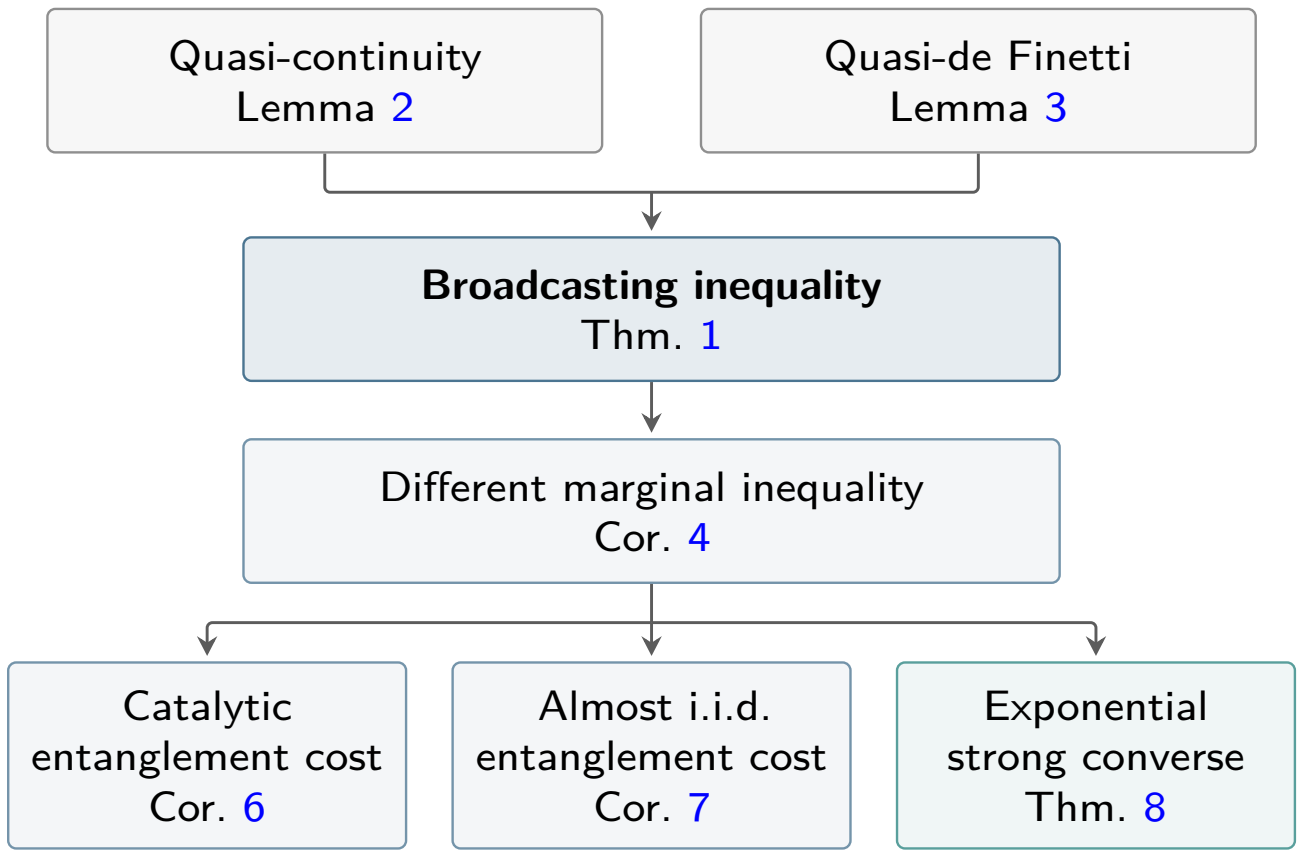

Throughout this paper, we consider pairs of systems $AB$, which we denote as a \emph{site}, and states on $A^mB^m$, i.e., on $m$ copies of $AB$, denoted by \emph{$m$ sites}. 
We make use of the purified distance of two states $\rho$ and $\sigma$, given by~\cite{purified}
\begin{align}
    P(\rho,\sigma):=\sqrt{1-\Vert \sqrt{\rho}\sqrt{\sigma}\Vert_1^2},
\end{align}
where $\Vert X \Vert_1 =\Tr(\sqrt{X^\dagger X})$ denotes the trace norm. We denote the maximally entangled state on an $M$-dimensional site pair by $\ket{\Phi_M} := \sum_{i=0}^{M-1} \ket{ii} / \sqrt{M}$, and its projector by
\begin{align}
    \Phi_M = \ketbra{\Phi_M}{\Phi_M}.
\end{align}
Note that $\Phi_2^{\otimes N} = \Phi_{2^N}$.

We are mainly concerned with the entanglement cost w.r.t.~LOCC (local operations and classical communication) operations~\cite{locc}. To define it for a quantum state $\rho$, we consider protocols, given by a sequence of pairs $(b_N\in \mathbb{N}, \Lambda_N\in \LOCC)_{N\in \mathbb{N}}$ that transform $b_N$ copies of Bell pairs into states $\Lambda_N(\Phi_2^{\otimes b_N})$ on $A^NB^N$ which, in the limit of large $N$, shall converge to $N$ copies of $\rho$. For any such protocol, we define its rate as $r:=\lim_{N\rightarrow \infty} b_N/N$, and the entanglement cost of the state is the smallest rate for which such a protocol exists. In other words, 
\begin{align}\label{eq:entcost}
    E_C(\rho) &:= \inf\{r\, :\, \exists(b_N, \Lambda_N)_{N\in \mathbb{N}}\,\text{s.t.} \limsup_{N\rightarrow \infty}b_N/N\leq r\nonumber \\
    &\hspace{5em}\,\wedge\,\lim_{N\rightarrow \infty}P(\Lambda_N(\Phi_2^{\otimes b_N}),\rho^{\otimes N})=0\}
\end{align}
Hayden, Horodecki and Terhal~\cite{hht} showed that
\begin{align}
 E_C(\rho)&=\lim_{n\to\infty}\frac{1}{n}
                E_F(\rho^{\otimes n}),\label{eq:hht}
\end{align}
where $E_F$ denotes the entanglement of formation, given by 
\begin{align}
 E_F(\rho)&=\min_{\{p_j,\psi_j\}}\sum_j p_j
                S(\Tr_B\psi_j).\label{eq:ef}
\end{align}
The minimum runs over
pure-state decompositions $\rho=\sum_jp_j\psi_j$, and
$S(X)=-\Tr(X\log X)$ is the von Neumann entropy.
Eq.~\eqref{eq:hht}
implies weak additivity, i.e.,
$E_C(\rho^{\otimes n})=nE_C(\rho)$.

Throughout this paper, we denote by $\rho$ a bipartite state on $AB$. 
An $m$-site state $\tau_m$ is called a \emph{broadcasting extension}
of $\rho$ if $(\tau_m)_{A_iB_i}=\rho$ for all $i=1,\ldots,m$, where $(\tau_m)_{A_iB_i}$ denotes the reduced bipartite state of systems $A_iB_i$~\cite{piani}.
We do not require $\tau_m$ to be permutation invariant. In particular,
we make no assumption on how $\tau_m$ is prepared.

With this fixed notation, we are in position to state our main result.
\begin{theorem}[Broadcasting]\label{thm:broadcasting}
    Let $\rho$ be a bipartite state on site $AB$ and for some $m\in \mathbb{N}$ let $\tau_m$ be a broadcasting extension of $\rho$.
    Then
    \begin{align}
        E_C(\tau_m) \geq mE_C(\rho).
    \end{align}
\end{theorem}

The analogous statement for other additive entanglement measures can
fail~\cite{ganardi}. Consider the logarithmic negativity
$E_N(X)=\log\tn{X^{T_B}}$, where $T_B$ denotes partial transposition
on Bob's systems~\cite{vidal}. Since the two terms in $\rho_*$ and $\tau_2$ have locally orthogonal
supports, we have
\begin{equation}
 E_N(\tau_2)=1 < 2\log(3/2)=2E_N(\rho_*).
\end{equation}

Before we start with the proof, we state two useful bounds which we use.
\begin{lemma}[Quasi continuity]\label{lem:qcont}
    Let $X$ and $Y$ be a bipartite states on systems $\tilde{A}\tilde{B}$ with $\dim(\tilde A) \leq \dim(\tilde B)$, and $Y=\Lambda_{\LOCC}(\Phi_2^{\otimes b})$, i.e., $Y$ is exactly preparable from $b$ shared Bell pairs via LOCC. Then
    \begin{align}
        E_C(X)\leq b+1+P(X,Y)^2\log \dim(\tilde{A}).
    \end{align}
\end{lemma}
At a first glance this almost looks like an ordinary asymptotic continuity statement, but the fact that we know that $Y_N$ can be prepared exactly allows us to improve the prefactor in front of the logarithmic term to be quadratic in the purified distance as opposed to (at best) linear. Also, there is an additional constant of $1$ added to the upper bound which is why we call this result a quasi continuity.
For the proof, see Appendix~\ref{app:qcont}.

\begin{lemma}[Quasi de~Finetti] \label{lem:qdefinetti}
    Let $\tau_m$ be a broadcasting extension of a bipartite state $\rho$. For fixed $N$ and $k \geq 1$ such that $mk \leq  N/2$, set
    \begin{align}
        \Omega_{N,k} := \Sym_N(\tau_m^{\otimes k} \otimes \rho^{\otimes (N-mk)}).
    \end{align}
    Then
    \begin{align}
        P(\Omega_{N,k}, \rho^{\otimes N}) \leq 2m(m-1) \sqrt{2^{D_{\max}(\tau_m \Vert \rho^{\otimes m})}-1}\frac{k}{N}.
    \end{align}
\end{lemma}
Thus, as long as the correlated blocks occupy at most half of the total number of sites, the purified distance between the symmetrized state and $\rho^{\otimes N}$ is bounded from above by a constant times $k/N$, where the constant depends only on the block state $\tau_m$.
The proof is found in Appendix~\ref{app:qdefinetti}.

\begin{proof}[Proof of Theorem \ref{thm:broadcasting}]
    We present the main steps of the proof here and defer two of the technical requirements into separate lemmas to increase readability.

    In order to link the entanglement costs of $\tau_m$ and that of $\rho$, consider two LOCC protocols $(b_n^{(\tau_m)}, \Lambda_n^{(\tau_m)})_n$ that prepares $\tau_m$ and $(b_n^{(\rho)}, \Lambda_n^{(\rho)})_n$ that prepares $\rho$. We consider a trivial concatenation of the two protocols, given by 
    \begin{align}
        (b_k^{(\tau_m)}+b_{N-mk}^{(\rho)},\Lambda_k^{(\tau_m)}\otimes \Lambda_{N-mk}^{(\rho)})_N
    \end{align}
    where 
    \begin{align}
        k := \lfloor \alpha N\rfloor
    \end{align}
    for some small $\alpha >0$.
    This protocol prepares states arbitrarily close to  $\tau_m^{\otimes k} \otimes \rho^{\otimes (N-mk)}$ in the limit of large $N$.

    For any fixed $N$, Alice can additionally choose  a permutation $\pi \in S_N$, where $S_N$ denotes the permutation group of $N$ elements and communicates her choice to Bob using classical communication. This allows them to permute their sites to form a state arbitrarily close to
    \begin{align}
        \Omega_{N,k} &:=\Sym_N[\tau_m^{\otimes k} \otimes \rho^{\otimes (N-mk)}] \nonumber \\
        &=\frac1{N!} \sum_{\pi \in S_N} V_\pi (\tau_m^{\otimes k} \otimes \rho^{\otimes (N-mk)})V_\pi^\dagger,
    \end{align}
    where $V_\pi$ permutes the sites according to $\pi$. Let us call the prepared states $Y_N$, such that 
    \begin{align}\label{eq:PYOmega}
        P(Y_N, \Omega_{N,k}) \rightarrow 0
    \end{align}
    for large $N$.

    Using Lemma~\ref{lem:qcont} with $X=\rho^{\otimes N}$ and the Bell pair count for $Y_N$ yields, together with the fact that entanglement cost is weakly additive:

    \begin{align}
        NE_C(\rho)&=E_C(\rho^{\otimes N}) \nonumber \\
        &\leq b_k^{(\tau_m)}+b_{N-mk}^{(\rho)}+1+P(\rho^{\otimes N}, Y_N)^2 N\log d_A
    \end{align}
    where we denote by $d_A=\dim(A)$ the dimension of Alice's single system. Divide both sides by $N$. Thus,
    \begin{align}
        E_C(\rho)&\leq \frac{b_k^{(\tau_m)}}{k} \frac{k}{N}+\frac{b_{N-mk}^{(\rho)}}{N-mk} \frac{N-mk}{N}\nonumber \\
        &\hspace{6em}+\frac{1}{N}+P(\rho^{\otimes N}, Y_N)^2 \log d_A \nonumber \\
        &= E_C(\tau_m)\alpha+E_C(\rho) (1-m\alpha)\nonumber \\
        &\hspace{6em}+P(\rho^{\otimes N}, Y_N)^2 \log d_A +o(1),
    \end{align}
    where we have used $k=\lfloor \alpha N\rfloor$ and the fact that $b_k^{(\tau_m)}/k$ approaches $E_C(\tau_m)$ from above if an optimal protocol is chosen (and likewise for $E_C(\rho)$). The finite corrections that vanish in the limit of $N\rightarrow \infty$ have been hidden, together with the term $1/N$, in the $o(1)$ term.
    
    Solving for $E_C(\tau_m)$ yields
    \begin{align}\label{eq:ECtauub1}
        E_C(\tau_m) \!\geq\! mE_C(\rho) \!-\! \frac1\alpha P(\rho^{\otimes N},Y_N)^2 \log d_A \!+\! o(1),
    \end{align}
    which already resembles the claimed bound, but we still have to show that the negative correction term proportional to $P(\rho^{\otimes N}, Y_N)^2$ vanishes.

    To that end, we first use the triangle inequality
    \begin{align}
        P(\rho^{\otimes N}, Y_N) \leq P(\rho^{\otimes N}, \Omega_{N,k}) + P(\Omega_{N,k}, Y_N).
    \end{align}
    The second term vanishes in the limit of large $N$ due to the construction of the protocol (Eq.~\eqref{eq:PYOmega}). For the first term, we need to adopt a de~Finetti-like result beyond i.i.d.~to bound the distance. We do so in Lemma~\ref{lem:qdefinetti}, where we show that  for $0 < \alpha \leq 1/(2m)$,
    \begin{align} \label{eq:POmegarhoN}
        P(\Omega_{N,k}, \rho^{\otimes N}) \leq c_m\alpha,
    \end{align}
    with some constant $c_m$ that only depends on $m$ and the distance of $\rho$ and $\tau_m$.
    
    Inserting this bound together with the triangle inequality into Eq.~\eqref{eq:ECtauub1} yields
    \begin{align}
        E_C(\tau_m)& \geq mE_C(\rho) - \frac1\alpha[P(\rho^{\otimes N}, \Omega_{N,k}) \nonumber \\
        &\hspace{6.5em}+ P(\Omega_{N,k}, Y_N)]^2\log d_A+o(1)
        \nonumber \\
        &\overset{\eqref{eq:POmegarhoN}}{\geq} mE_C(\rho) - \frac1\alpha[c_m\alpha \nonumber \\
        &\hspace{6.5em}+ P(\Omega_{N,k}, Y_N)]^2\log d_A+o(1) \nonumber \\
        &\overset{N\rightarrow \infty}{\longrightarrow} mE_C(\rho) -  c_m^2\alpha\log d_A.
    \end{align}
    Taking finally the limit $\alpha \rightarrow 0$ proves the claim.
\end{proof}

\section{States with given marginals and catalysis}

In fact, one can lift the assumption of equal marginals and consider arbitrary $m$-copy states:
\begin{corollary}[Different marginals]\label{cor:diffmarg}
    Let $\tau_m$ be a state on $A^mB^m$ with possible different single-pair marginal states $\rho_i = (\tau_m)_{A_iB_i}$, then 
    \begin{enumerate}
        \item \begin{align}
            E_C(\tau_m) \geq mE_C(\bar \rho)
        \end{align}
        with $\bar\rho = \frac{1}{m} \sum_{i=1}^m\rho_i$.
        \item \begin{align}
            E_C(\tau_m) \geq E_C(\rho_1 \otimes \rho_2 \otimes \ldots \otimes \rho_m),
        \end{align}
        i.e., any form of correlation can only increase the cost.
    \end{enumerate}
\end{corollary}
\begin{proof}
    For the first claim, consider a protocol which prepares $\tau_m$ at rate $E_C(\tau_m)$. Then Alice and Bob can also produce the state $\bar\tau_m := \Sym_m(\tau_m)$ by drawing random permutations and communicating their choice classically, thus, $E_C(\tau_m)\geq E_C(\bar\tau_m)$. Now, $\bar\tau_m$ has equal single-site marginals $\bar\rho = \frac{1}{m} \sum_{i=1}^m\rho_i$. Using Theorem~\ref{thm:broadcasting}, we get $E_C(\tau_m) \geq E_C(\bar\tau_m) \geq mE_C(\bar\rho)$.

    For the second claim, consider the state $\tau_m^{\otimes m}$ and denote the sites of the $j$'th copy of $\tau_m$ by $A_1^{(j)}B_1^{(j)}\ldots A_m^{(j)}B_m^{(j)}$. Rearrange all $m^2$ sites into groups of $m$ in the following cyclic way:
    \begin{align}
    \begin{matrix}
        (A_1^{(1)}B_1^{(1)}&A_2^{(2)}B_2^{(2)}&\ldots& A_m^{(m)}B_m^{(m)}) \\
        (A_1^{(2)}B_1^{(2)}&A_2^{(3)}B_2^{(3)}&\ldots& A_m^{(1)}B_m^{(1)}) \\
        \vdots &&& \\
        (A_1^{(m)}B_1^{(m)}&A_2^{(1)}B_2^{(1)}&\ldots& A_m^{(m-1)}B_m^{(m-1)})
    \end{matrix},
    \end{align}
    thus, every row corresponds to one of $m$ multisystems, each with marginal $\rho_1 \otimes \ldots \otimes \rho_m$, such that we can apply Theorem~\ref{thm:broadcasting} together with weak additivity of entanglement cost. This yields
    \begin{align}
        E_C(\tau_m) = \frac1m E_C(\tau_m^{\otimes m}) \geq E_C(\rho_1 \otimes \ldots \otimes \rho_m).
    \end{align}
\end{proof}

\subsection{Marginal entanglement cost}
We now turn to the less restrictive case of marginal cost, where instead of global convergence to the target state, we only demand that the single site marginals converge~\cite{gks}. Formally, 
\begin{align}\label{eq:marginal}
        E_C^{\rm m}(\rho) &:= \inf\{r\, :\, \exists(b_N, \Lambda_N)_{N\in \mathbb{N}}\,\text{s.t.} \limsup_{N\rightarrow \infty}b_N/N\leq r\nonumber \\
    &\hspace{0.1em}\,\wedge\,\lim_{N\rightarrow \infty}\max_{1\le i\le N}\tn{\Lambda_N(\Phi_2^{\otimes b_N})_{A_iB_i}-\rho}=0\}.
\end{align}
Note that using the trace norm instead of the purified distance does not change the quantity~\cite{fvdg}.
It suffices, in fact, that the average marginal
$\bar Y_N=N^{-1}\sum_i \Lambda_N(\Phi_2^{\otimes b_N})_{A_iB_i}$ converges to $\rho$. Alice
and Bob can always symmetrize the output $\Lambda_N(\Phi^{\otimes b_N})$ to make each marginal equal to
$\bar Y_n$.

\begin{corollary}\label{cor:marginal}
For every bipartite state $\rho$,
\begin{equation}
 \EC^{\mathrm m}(\rho)=\EC(\rho).
 \label{eq:margcost}
\end{equation}
\end{corollary}
\begin{proof}
Any protocol preparing $\rho^{\otimes n}$ with vanishing error
fulfills Eq.~\eqref{eq:marginal}. Conversely, by LOCC monotonicity
and Corollary~\ref{cor:diffmarg},
\begin{equation}
 \log M_n\ge\EC(Y_n)\ge n\EC(\bar Y_n).
 \label{eq:master}
\end{equation}
The right-hand side divided by $n$ tends to $\EC(\rho)$ by
continuity of the entanglement cost~\cite{winter}. Note that
continuity is only needed on a single pair of systems.
\end{proof}

\subsection{Correlated catalysis}

In a correlated catalytic protocol, Alice and Bob additionally share
a bipartite state $\xi_n$ on a system $C=C_A C_B$. They apply an
LOCC channel such that
\begin{equation}
 Z_n=\Lambda_n(\Phi_{M_n}\otimes\xi_n),\qquad (Z_n)_C=\xi_n .
 \label{eq:catalyst}
\end{equation}
The dimension of the catalyst may depend on $n$. The catalyst must
be returned exactly, but may be correlated with the output
$Y_n=\Tr_C Z_n$. The correlated catalytic entanglement cost
$\EC^{\mathrm{cat}}(\rho)$ is the infimum of the rates for which
$P(Y_n,\rho^{\otimes n})\to0$.

In Ref.~\cite{gks}, it was shown that the catalytic cost equals the marginal cost. Thus:
\begin{corollary}\label{cor:catalysis}
For every bipartite state $\rho$,
\begin{equation}
 \EC^{\mathrm{cat}}(\rho)=\EC^{\mathrm m}(\rho)=\EC(\rho).
\end{equation}
\end{corollary}

\section{Almost i.i.d. states}
\label{sec:almost}

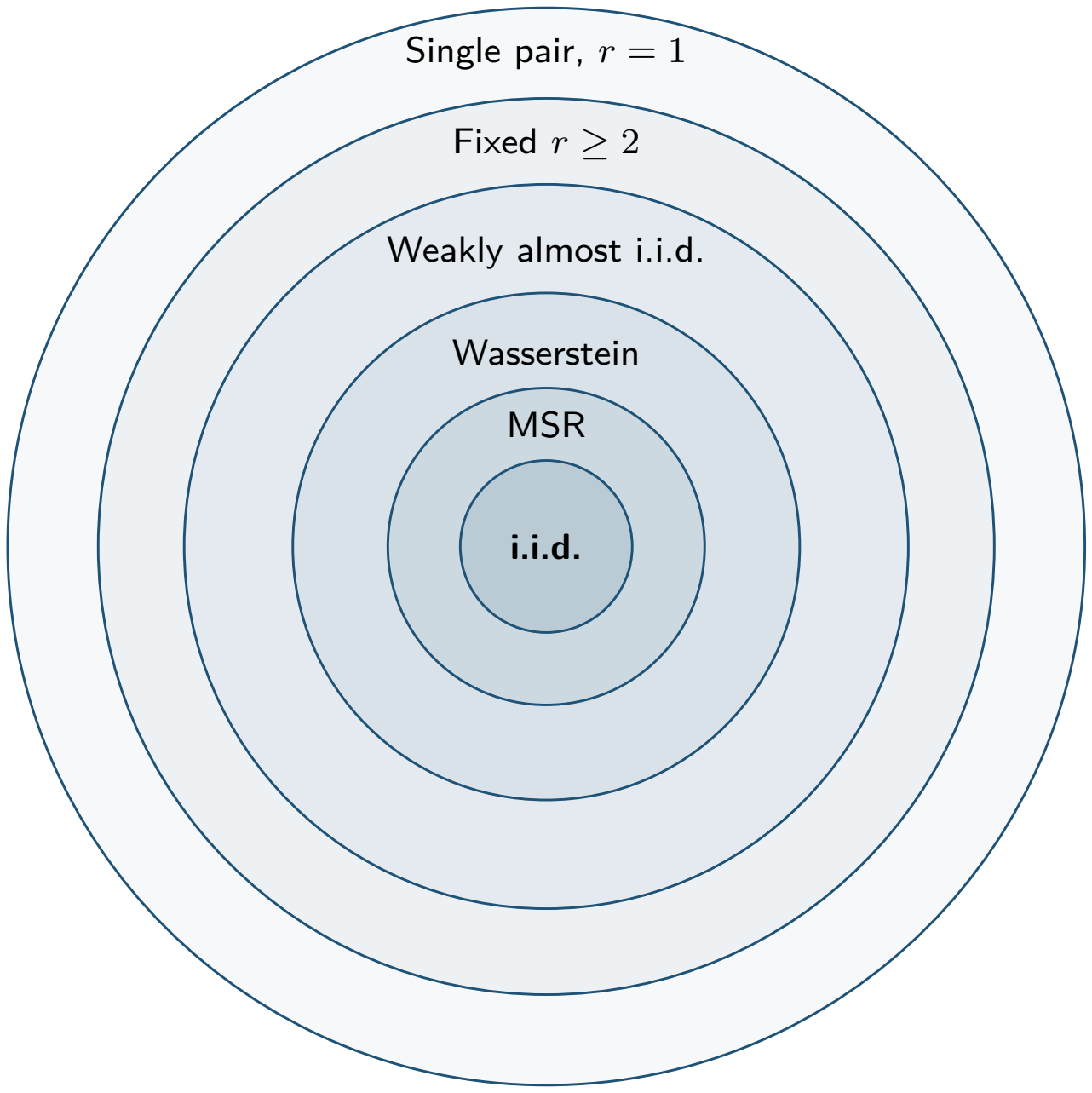
\begin{figure}[t]
\centering
\begin{tikzpicture}[
    x=1pt,y=1pt,
    font=\sffamily\footnotesize
]
    
    \foreach \rad/\shade in {119/4,99/8,80/12,56/17,35/22,19/30}{
        \filldraw[
            fill=inkblue!\shade,
            draw=inkblue,
            line width=.55pt
        ] (0,0) circle[radius=\rad pt];
    }

    \node at (0,109) {Single pair, $r=1$};
    \node at (0,89) {Fixed $r\geq 2$};
    \node at (0,65) {Weakly almost i.i.d.};
    \node at (0,43) {Wasserstein};
    \node at (0,27) {MSR};
    \node[font=\sffamily\bfseries\footnotesize] at (0,0) {i.i.d.};

\end{tikzpicture}
\caption{\label{fig:classes}
Inclusion relations between the different classes of almost
i.i.d.\ target sequences. All classes yield the same minimum
asymptotic entanglement cost $\EC(\rho)$.}
\end{figure}

We now transition to the case of almost i.i.d.~by asking the question what happens if, for each fixed number of sites $N$, we allow for a broader class of target states instead of $\rho^{\otimes N}$? To that end, we consider a sequence $\seq=(\omega_N)_N$ of $N$-site states and a
target state $\rho$. Depending on the concrete notion, the sequence $\seq \in \mathcal{A}(\rho)$ is chosen from a different set $\mathcal{A}(\rho)$ of allowed sequences.
For any such class, the corresponding cost is defined as
\begin{align}
    E_C^{\mathcal{A}(\rho)}(\rho) &:= \inf_{\seq \in \mathcal A}\{r\, :\, \exists(b_N, \Lambda_N)_{N\in \mathbb{N}}\,\text{s.t.} \limsup_{N\rightarrow \infty}b_N/N\leq r\nonumber \\
    &\hspace{3em}\,\wedge\,\lim_{N\rightarrow \infty} \Vert\Lambda_N(\Phi_2^{\otimes b_N}) - \omega_N\Vert_1=0\}.  
\end{align}
Figure~\ref{fig:classes} summarizes the
most common notions of almost i.i.d.\ sequences.

\emph{Fixed-size marginals.} For a subset $I$ of the $n$ sites,
let $(\omega_n)_I$ denote the corresponding marginal and set
\begin{equation}
 \Delta_r(\omega_n)=\binom nr^{-1}
   \sum_{|I|=r}\tn{(\omega_n)_I-\rho^{\otimes r}} .
 \label{eq:weak}
\end{equation}
We consider all sequences for which $\Delta_r(\omega_n)\to0$ for a fixed $r$, with $r=1$
giving the average single-pair error, and denote the corresponding cost by $E_C^{r}(\rho)$. A sequence is \emph{weakly
almost i.i.d.} if this holds for every fixed $r$~\cite{gdl,weak}, with associated cost $E_C^{\rm weak}(\rho)$.

\emph{Wasserstein almost i.i.d.} The quantum Wasserstein distance of
order one between two $n$-site states is~\cite{wone}
\begin{equation}
 W_1(X,Y)=\frac12\min_{\{H_i\}}\sum_{i=1}^n\tn{H_i},
 \label{eq:wone}
\end{equation}
where $H_i=H_i^\dagger$, $\sum_iH_i=X-Y$ and $\Tr_{A_iB_i}H_i=0$.
A sequence is Wasserstein almost i.i.d.\ if
$W_1(\omega_n,\rho^{\otimes n})/n\to0$~\cite{gdl}. We denote the corresponding cost by $E_C^{\rm Was.}(\rho)$.

\emph{MSR almost i.i.d.} In the definition of Mazzola, Sutter and
Renner~\cite{msr}, each $\omega_n$ has a permutation-invariant
extension on $(ABE)^n$ supported on the span of the vectors
\begin{equation}
 V_\pi\bigl(\ket{\psi}^{\otimes(n-r_n)}\otimes\ket{v}\bigr),
 \label{eq:msr}
\end{equation}
where $\ket{\psi}_{ABE}$ is a fixed purification of $\rho$,
$\ket{v}$ is arbitrary on $r_n=o(n)$ sites and $V_\pi$ permutes the
$n$ triples according to some permutation $\pi$. The sites occupied by $\ket{v}$ are the defect sites.
We denote the corresponding cost by $E_C^{\rm MSR}(\rho)$.

The MSR condition is known to imply the Wasserstein condition, which implies
the weak condition~\cite{gdl}. Both inclusions are strict.
Taking the partial trace gives $\Delta_j\le\Delta_r$ for $j\le r$.

Additionally, the sequence $\omega_n = \rho^{\otimes n}$ fulfills the MSR condition. Thus, we get
\begin{corollary}\label{cor:almostiid}
    For all bipartite quantum states $\rho$,
    \begin{multline}
        E_C^{\rm m}(\rho) =E_C^{r}(\rho)=E_C^{\rm weak}(\rho)\\=E_C^{\rm Was.}(\rho)=E_C^{\rm MSR}(\rho)=E_C(\rho).
    \end{multline}
\end{corollary}
Thus, the operational interpretation of $E_C(\rho)$ as the minimum asymptotic number of Bell pairs required per copy is robust under all relaxations of the i.i.d.~assumption considered here.

\section{Exponential strong converse}
\label{sec:converse}

The definition of the entanglement cost leaves open whether a
smaller rate suffices if one tolerates a fixed nonzero error.
A \emph{strong converse} means that at any fixed rate below the
entanglement cost the fidelity tends to zero for every protocol.
We call the strong converse \emph{exponential} if the fidelity is
bounded from above by an exponentially decreasing function of $n$.

\begin{theorem}[Exponential strong converse]\label{thm:sc}
Let $\rho$ be a bipartite state and $0\le R<\EC(\rho)$. There are
constants $A<\infty$ and $\gamma>0$ depending only on $\rho$ and $R$
such that, for every $n$, every $M$ with $\log M\le nR$ and every
LOCC channel $\Lambda$,
\begin{equation}
 F\bigl(\Lambda(\Phi_M),\rho^{\otimes n}\bigr)
             \le A\exp(-\gamma n).
 \label{eq:sc}
\end{equation}
\end{theorem}

The entanglement cost is thus the same for any fixed error tolerance
$0<\varepsilon<1$ in purified distance.

The proof relies on an LOCC sampling test in which Alice and Bob perform
local informationally complete measurements on a uniformly chosen subset
of the pairs and compare the empirical outcome distribution with that
expected for $\rho$. The i.i.d.\ target passes this test with exponentially
high probability. For an arbitrary input, the Hoeffding bound ensures that, unless the acceptance
probability is exponentially small, the average marginal of the
remaining pairs is close to $\rho$.
The broadcasting inequality and continuity of the entanglement cost,
together with the monotonicity of the Schmidt number under postselected
LOCC, then rule out such an acceptance probability at rates
$R<E_C(\rho)$. Monotonicity of the fidelity under the LOCC test yields
the exponential decay. The details are provided in Appendix \ref{app:cost_strong_converse}.

\section{Discussion}
In this paper, we have shown that Alice and Bob cannot lower the
entanglement cost of a bipartite state $\rho$ by allowing correlations
between the copies they prepare. More generally, among all states
with prescribed pair marginals, the product of these marginals
minimizes the entanglement cost. Even if Alice and Bob require only
that the state of a uniformly chosen pair approaches $\rho$, they
still need $\EC(\rho)$ Bell pairs per copy in the asymptotic limit.
Consequently, all notions of almost i.i.d.\ preparation considered
here yield the same minimum rate.

An immediate consequence concerns the irreversibility of entanglement
manipulation. In Ref.~\cite{gks} the authors showed that a
catalyst cannot increase the rate at which Alice and Bob distill
Bell pairs from a distillable state. For the reverse process, we
have shown that a catalyst cannot lower the entanglement cost of
any bipartite state, including a bound entangled state. This holds
even if the catalyst remains correlated with the output, provided
its marginal state is returned exactly. Thus, for every distillable
state, correlated catalysis leaves the gap between entanglement
cost and distillable entanglement unchanged.

We have further shown that, at any fixed rate below $\EC(\rho)$,
the fidelity with $\rho^{\otimes n}$ vanishes exponentially in $n$.
A single LOCC test suffices to distinguish $\rho^{\otimes n}$ from
the output of every protocol operating at this rate. Alice and Bob
measure only a randomly chosen fraction of the pairs, and both error
probabilities decrease exponentially with $n$. For correlated targets,
however, the global fidelity may remain bounded away from zero even
when every pair has marginal $\rho$.

Our results suggest a more general question. For transformations
into a pure state, allowing correlations between the output pairs
cannot increase the asymptotic conversion rate~\cite{gks}. Since
bipartite pure entangled states can be reversibly converted into
Bell pairs in the asymptotic limit~\cite{bbps}, our results imply
the same whenever the initial state is pure. It is still an open question, whether the same holds for two mixed entangled states.

\section{Acknowledgments}
\begin{acknowledgments}
TVK acknowledges Alexander Streltsov and Ray Ganardi for numerous discussions on catalytic entanglement cost.

This work was supported by the Federal Ministry of Research, Technology and Space (BMFTR; projects QR.N, grant no.~16KIS2202, and QSolid, grant no.~13N16163) and by the Deutsche Forschungsgemeinschaft (DFG, German Research Foundation) under Germany's Excellence Strategy -- Cluster of Excellence Matter and Light for Quantum Computing (ML4Q), EXC 2004/2 -- 390534769. 

The authors acknowledge help of ChatGPT (OpenAI, GPT-6.2
Astra and GPT-6.3 Astra) for deriving some of the results.
\end{acknowledgments}

\textit{Note added:}
While finalizing this manuscript, we became aware of two concurrent
works~\cite{schmitt2026marginal,mazzola2026replica} that also establish
the broadcasting inequality using proof techniques different from ours.

\bibliography{citations_new}

\appendix
\setcounter{secnumdepth}{2}

\newpage

\section{Proof of quasi continuity (Lemma~\ref{lem:qcont})}\label{app:qcont}

\begin{proof}

Here, we prove Lemma~\ref{lem:qcont}. 
Let $d=\min\{d_{\tilde A},d_{\tilde B}\}$, and take all logarithms to base two.

\medskip
\noindent\textit{Step 1. Bound the entanglement cost.}
Fix any pure-state decomposition
$\mathcal E=\{p_i,\ket{x_i}\}$ of $X$, and let
$\vec{\lambda}_i=(\lambda_{i,1},\ldots,\lambda_{i,d})$ denote the squared
Schmidt coefficients of $\ket{x_i}$ in decreasing order. Since
$E_C(X)\le E_F(X)$, the definition of entanglement of formation gives
\begin{align}
    E_C(X)
    &\le E_F(X)
    \le \sum_i p_i S\!\left(
        \operatorname{Tr}_{\tilde B}\ketbra{x_i}{x_i}
    \right)
    = \sum_i p_i H(\vec{\lambda}_i).
\end{align}
If $2^b \geq d$, the claim follows from $E_C(X)\leq \log(d)\leq b$. Otherwise, we split $\vec \lambda_i$ into two parts by defining 
\begin{align}
    \vec{q}_i &:= (\lambda_{i,1},\ldots,\lambda_{i,2^b})/(1-u_i),\\
    \vec{r}_i &:= (\lambda_{i,2^b+1},\ldots,\lambda_{i,d})/u_i,
\end{align}
with $u_i := \sum_{j=2^b+1}^{d}\lambda_{i,j}$. Should $u_i=0$, $\vec{r}_i$ remains undefined and we set $H(\vec{r}_i)=0$.  
The entropy of $\vec{\lambda}_i$ can then be written as
\begin{align}
    H(\vec{\lambda}_i)&:=-\sum_{j}\lambda_{ij} \log\lambda_{ij} \nonumber \\
    &= h(u_i) + u_i H(\vec{r}_i) + (1-u_i)H(\vec{q}_i),
\end{align}
with $h(u_i) = -u_i \log u_i - (1-u_i) \log(1-u_i)$ the binary Shannon entropy which is no larger than $1$, as the Shannon entropy of an $n$-element probability distribution cannot exceed $\log n$. Thus, we can upper bound
\begin{align}
    H(\vec{\lambda}_i) &\leq 1 + u_i \log(d-2^b) + (1-u_i)\log(2^b) \nonumber \\
    &\leq 1 + u_i \log(d) + b.
\end{align}

Averaging over $i$ yields
\begin{align}
    E_C(X)
    \le b+1+\left(\sum_i p_i u_i\right)\log d.
\end{align}

\medskip
\noindent\textit{Step 2. Bound the average tail weight.}
By the one-shot entanglement dilution formula
of Buscemi and Datta~\cite[Lemma~1]{buscemi2011entanglement},
\begin{align}
    \min_{\mathcal E}\sum_i p_i u_i
    &= \min_{\Lambda\in\LOCC}
       P\!\left(X,\Lambda(\Phi_2^{\otimes b})\right)^2
    \le P(X,Y)^2,
\end{align}
where the inequality follows because $Y$ is preparable from $b$ Bell
pairs by LOCC. Applying Step~1 to a minimizing decomposition gives
\begin{align}
    E_C(X)\le b+1+P(X,Y)^2\log d,
\end{align}
as claimed.

\end{proof}

\section{Proof of quasi de Finetti (Lemma~\ref{lem:qdefinetti})} \label{app:qdefinetti}

\begin{proof}
Here, we prove Lemma~\ref{lem:qdefinetti} by deriving an upper bound on the purified distance $P(\rho^{\otimes N}, \Omega_{N,k})$ between $\rho^{\otimes N}$ and the symmetrized state \begin{align}\label{eq:OmegaNk}
    \Omega_{N,k} := \Sym_N[\tau_m^{\otimes k} \otimes \rho^{\otimes (N-mk)}],
\end{align}
where $\tau_m$ denotes an $m$-site broadcasting extension of $\rho$ and $\Sym_N(X) = \frac{1}{N!}\sum_{\pi \in S_N} V_\pi X V_\pi^\dagger$ is the symmetrization of the $N$ sites with $S_N$ the permutation group and $V_\pi$ the unitary representation permuting the tensor factors according to $\pi\in S_N$.
If $m=1$, $\tau_1 = \rho$ and there is nothing to prove. Thus, assume $m \geq 2$.

\noindent \textbf{Part 1: Bounding $P(\rho^{\otimes L}, \Omega_{L,1})$.}

In order to show the statement, we first derive an upper bound for a single copy and $L\geq N-mk$ total sites, i.e., $P(\rho^{\otimes L}, \Omega_{L,1})$. We then generalize it iteratively to multiple copies in part 2.

To bound the single copy distance, we make use of the entropy-fidelity inequality \cite{fawzi2015markov}  
\begin{align}\label{eq:entropyfidelity}
    P(\rho^{\otimes L}, \Omega_{L,1}) \leq \sqrt{1-2^{-D(\Omega_{L,1}\Vert \rho^{\otimes L})}},
\end{align} where $D(X\Vert Y) = \Tr(X \log X) - \Tr(X \log Y)$ denotes the relative entropy. We now further upper bound $D( \Omega_{L,1}\Vert\rho^{\otimes L})$.

\noindent \textbf{1a: Bounding $D(\Omega_{L,1}\Vert \rho^{\otimes L})$.}

We split the $L$ sites into $R = \{1,\ldots,m\}$ and $T = \{m+1,\ldots, L\}$ and set  
\begin{align}
    \eta_L = \tau_m \otimes \rho^{\otimes (L-m)},
\end{align}
i.e., a copy of $\tau_m$ on $R$ and i.i.d.~copies of $\rho$ on $T$, such that $\Omega_{L,1} = \Sym_L(\eta_L)$. Since $\Omega_{L,1}$ and $\rho^{\otimes L}$ are permutationally symmetric, we have
\begin{align} \label{eq:trlogequal}
    \Tr(\eta_L \log \Omega_{L,1}) &= \Tr(\Omega_{L,1}\log \Omega_{L,1}),\nonumber \\
    \Tr(\eta_L \log \rho^{\otimes L})&=\Tr(\Omega_{L,1}\log \rho^{\otimes L}). 
\end{align}
This gives 
\begin{align}
    D(\Omega_{L,1}\Vert \rho^{\otimes L}) &= \Tr(\Omega_{L,1}\log \Omega_{L,1}) - \Tr(\Omega_{L,1}\log \rho^{\otimes L}) \nonumber \\
    &\overset{\eqref{eq:trlogequal}}{=} \Tr(\eta_L\log \Omega_{L,1}) - \Tr(\eta_L\log \rho^{\otimes L}) \nonumber \\
    &= D(\eta_L \Vert \rho^{\otimes L}) - D(\eta_L \Vert \Omega_{L,1}).
\end{align}
The first term can be simplified via $D(\eta_L \Vert \rho^{\otimes L}) = D(\tau_m \otimes \rho^{\otimes (L-m)} \Vert \rho^{\otimes L}) = D(\tau_m \Vert \rho^{\otimes m})$, since the common tensor product factors on $T$ do not affect the relative entropy. The second term can be lower bounded by tracing out the sites $T=\{m+1, m+2, \ldots, L\}$, since that can only decrease the relative entropy, thus
\begin{align}
    D(\eta_L \Vert \Omega_{L,1}) \geq D(\tau_m \Vert \Omega^{R}),
\end{align}
with
\begin{align}
    \Omega^R := \Tr_T(\Omega_{L,1}).
\end{align}
Combined, this yields the first intermediate upper bound on $D(\Omega_{L,1} \Vert \rho^{\otimes L})$, namely
\begin{align}\label{eq:DLub1}
    D(\Omega_{L,1}\Vert \rho^{\otimes L}) &\leq D(\tau_m \Vert \rho^{\otimes m}) - D(\tau_m \Vert \Omega^R) \nonumber\\
    &= \Tr(\tau_m \log \Omega^R) - \Tr(\tau_m \log(\rho^{\otimes m})). 
\end{align}
For the next bounds, we make use of the max-relative entropy of two states, given by \cite{datta2009minmax}
\begin{align}
    D_{\max}(X \Vert Y):=\inf \{ \lambda \,:\, X\leq 2^\lambda Y\},
\end{align}
such that $\Omega^R \leq 2^{D_{\max}(\Omega^R \Vert \rho^{\otimes m})} \rho^{\otimes m}$. Since $\log$ is an operator monotone, taking the expectation value with $\tau_m$ yields
\begin{align}
    \Tr(\tau_m \log\Omega^R) \leq D_{\max}(\Omega^R \Vert \rho^{\otimes m}) + \Tr[\tau_m\log(\rho^{\otimes m})]
\end{align}
(note that, if $\Omega^R$ is not full rank, the same bound can be derived by first adding $\epsilon \one$ to both sides of the inequality prior to taking the logarithm and taking the limit $\epsilon\rightarrow 0$ after forming the expectation value).

This allows us to further bound Eq.~\eqref{eq:DLub1}:
\begin{align} \label{eq:DrhoLOmegabound}
    D(\Omega_{L,1}\Vert \rho^{\otimes L}) &\leq \Tr(\tau_m \log \Omega^R) - \Tr[\tau_m \log(\rho^{\otimes m})] \nonumber \\
    &\leq D_{\max}(\Omega^R \Vert \rho^{\otimes m}).
\end{align}

\noindent \textbf{1b: Bounding $D_{\max}(\Omega^R \Vert \rho^{\otimes m})$.}

To bound the max-relative entropy, we find a nontrivial factor $r$ such that $\Omega^R \leq 2^r \rho^{\otimes m}$. 

To that end, expand $\Omega_{L,1}$ in terms of permutations,
\begin{align}
    \Omega_{L,1} = \frac1{L!}\sum_{\pi \in S_L} V_\pi \tau_m \otimes \rho^{\otimes (L-m)}V_\pi^\dagger.
\end{align}
Let us split the sum over all permutations according to the number of sites in $R$ that are permuted to sites in $R$, i.e., we set 
\begin{align}\label{eq:Skdef}
    \mathcal{S}_k := \{\pi \in S_L\,:\, |\pi(R)\cap R|=k\},
\end{align}
where $\pi(R)=\{\pi(1),\ldots,\pi(m)\}$. Note that $S_L = \dot\cup_{k=0}^m \mathcal S_k$. This is visualized in Fig.~\ref{fig:qdefinettiL}. 

\begin{figure}
    \centering
    \begingroup
\definecolor{overlapBlock}{HTML}{285D7B}%
\definecolor{overlapOther}{HTML}{9F4F20}%
\definecolor{overlapInk}{HTML}{273943}%
\begin{tikzpicture}[
  x=1cm, y=1cm,
  text=overlapInk,
  font=\small,
  group box/.style={rounded corners=3pt, line width=0.55pt},
  output box/.style={group box, dash pattern=on 2pt off 1.65pt},
  heading/.style={font=\footnotesize\sffamily\bfseries},
  site number/.style={font=\footnotesize, text=overlapInk!85},
  site pair/.style={line width=0.85pt, line cap=round},
  grouping brace/.style={
    draw=overlapInk!65, line width=0.5pt, decorate,
    decoration={brace, mirror, amplitude=3.5pt}
  },
  route/.style={
    -{Stealth[length=2mm,width=1.45mm]}, line width=0.8pt,
    line cap=round, preaction={draw=white, line width=2.65pt, -}
  }
]
  
  \draw[group box, draw=overlapBlock!50, fill=overlapBlock!6]
    (1.29,3.73) rectangle (2.83,1.99);
  \draw[group box, draw=overlapOther!50, fill=overlapOther!5]
    (1.29,1.78) rectangle (2.83,0.63);
  \draw[output box, draw=overlapBlock!75, fill=overlapBlock!5]
    (5.66,3.73) rectangle (7.20,1.99);
  \draw[output box, draw=overlapInk!40, fill=overlapInk!3]
    (5.66,1.78) rectangle (7.20,0.63);

  \node[font=\normalsize] at (4.245,4.07) {$\pi$};

  \draw[grouping brace] (1.16,3.69) -- (1.16,2.03);
  \draw[grouping brace] (1.16,1.74) -- (1.16,0.67);
  \node[align=center] at (0.48,2.86) {$m$};
  \node[align=center] at (0.48,1.205) {$L-m$};
  \node[anchor=west] at (7.30,2.86) {$R$};
  \node[anchor=west] at (7.30,1.205) {$T$};

  \foreach \site/\row in {1/3.45,2/2.86,3/2.27,4/1.50,5/0.91} {
    \coordinate (input-\site) at (2.97,\row);
    \coordinate (output-\site) at (5.52,\row);
    \node[site number] at (1.52,\row) {\site};
    \node[site number] at (5.89,\row) {\site};
  }

  \foreach \source/\target/\ink/\markerfill/\leave/\approach in {
    4/5/overlapOther/white/0.91/0.94,
    5/3/overlapOther/white/1.10/0.86,
    1/4/overlapBlock/overlapBlock/0.48/1.35,
    3/1/overlapBlock/overlapBlock/1.29/0.63,
    2/2/overlapBlock/overlapBlock/0.90/0.90
  } {
    \draw[route, draw=\ink]
      (input-\source) .. controls +(\leave,0) and +(-\approach,0)
      .. (output-\target);

    \foreach \firstdot/\lastdot/\endpoint in {
      1.85/2.56/input-\source,
      6.22/6.93/output-\target
    } {
      \draw[site pair, draw=\ink]
        (\firstdot,0 |- \endpoint) -- (\lastdot,0 |- \endpoint);
      \foreach \dotx in {\firstdot,\lastdot} {
        \draw[draw=\ink, fill=\markerfill, line width=0.7pt]
          (\dotx,0 |- \endpoint) circle[radius=1.45pt];
      }
    }
  }

  \node[font=\normalsize] at (3.85,0.17)
    {$|\pi(R)\cap R|=2 \quad\Longrightarrow\quad \pi\in \mathcal{S}_2$};
\end{tikzpicture}%
\endgroup

    \caption{Visualization of the distribution of a permutation $\pi$ into the sets $\mathcal{S}_k$ in Eq.~\eqref{eq:Skdef}: For a fixed permutation $\pi$, we count how many of the first $m$ of the total of $L$ sites remain located within the first $m$ sites, denoted by $R$. In this example, two sites remain, thus, $\pi \in \mathcal{S}_2$.}
    \label{fig:qdefinettiL}
\end{figure}
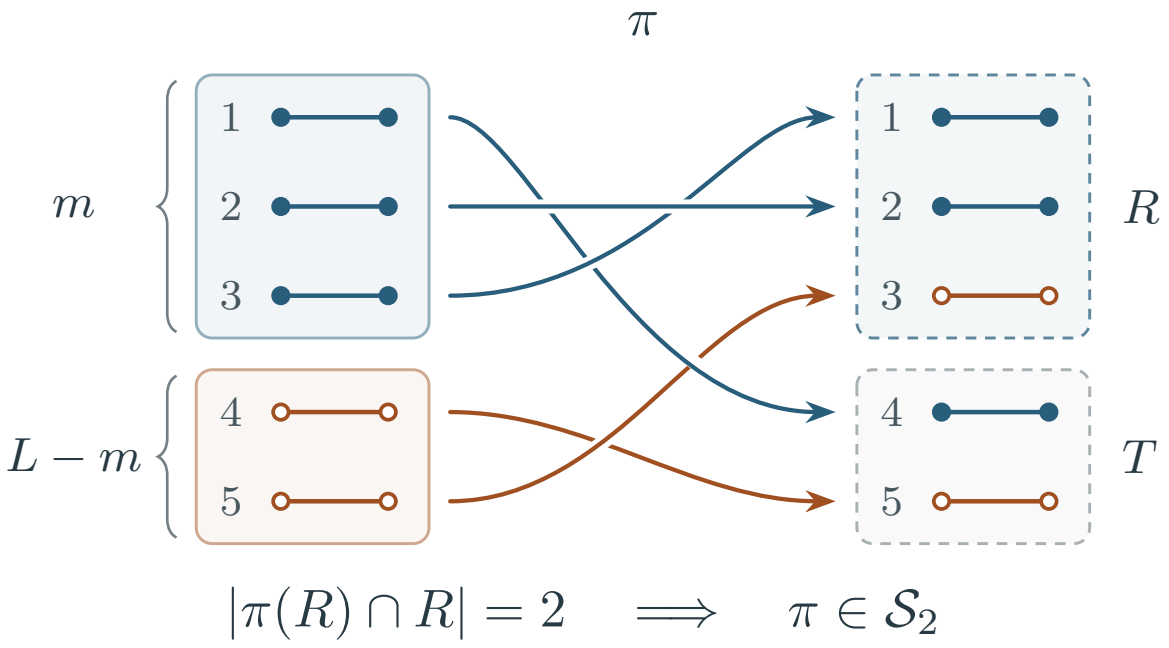

Now, let us consider what happens when taking $\Omega^R = \Tr_T(\Omega_{L,1})$ to each term $V_\pi \tau_m \otimes \rho^{\otimes (L-m)}V_\pi^\dagger$ in $\Omega_{L,1}$ according to the set $\mathcal{S}_k$ that $\pi$ belongs to.

-- If $\pi \in \mathcal S_0$, then $\Tr_T(V_\pi \tau_m \otimes \rho^{\otimes (L-m)}V_\pi^\dagger) = \rho^{\otimes m}$.

-- If $\pi \in \mathcal S_1$, then one of the sites of $\tau_m$ remains in $R$. The partial trace over $T$ thus leaves a single-site marginal of $\tau_m$ which equals $\rho$, as $\tau_m$ is a broadcasting extension of $\rho$.

-- Otherwise, at least two sites of $\tau_m$ remain in $R$. In these cases we use
\begin{align}
    &&\tau_m &\leq 2^{D_{\max}(\tau_m \Vert \rho^{\otimes m})}\rho^{\otimes m} \nonumber \\
    \Rightarrow && \tau_m \otimes \rho^{\otimes (L-m)} &\leq 2^{D_{\max}(\tau_m \Vert \rho^{\otimes m})}\rho^{\otimes L}\nonumber \\
    \Rightarrow && V_\pi \tau_m \otimes \rho^{\otimes (L-m)}V_\pi^\dagger &\leq 2^{D_{\max}(\tau_m \Vert \rho^{\otimes m})}\rho^{\otimes L}\nonumber \\
    \Rightarrow && \Tr_T(V_\pi \tau_m \otimes \rho^{\otimes (L-m)}V_\pi^\dagger) &\leq 2^{D_{\max}(\tau_m \Vert \rho^{\otimes m})}\rho^{\otimes m}.
\end{align}
In the third line, we have used that the right-hand side is permutationally symmetric and in the fourth line we have used that partial trace preserves matrix inequalities. 

Combining all cases yields
\begin{align}
    \Omega^R &\leq \frac1{L!}\left(\sum_{\pi \in \mathcal S_0 \cup \mathcal S_1} \rho^{\otimes m} +  \sum_{k=2}^m \sum_{\pi \in \mathcal S_k} 2^{D_{\max}(\tau_m \Vert \rho^{\otimes m})} \rho^{\otimes m}\right) \nonumber \\
    &= [p + (1-p)2^{D_{\max}(\tau_m \Vert \rho^{\otimes m})}]\rho^{\otimes m},
\end{align}
with $p = |\mathcal S_0 \cup \mathcal S_1| / L!$ the probability that a randomly selected permutations is in $\mathcal S_0$ or $\mathcal S_1$. Thus,
\begin{align} \label{eq:maxentbound}
    D_{\max}(\Omega^R\Vert \rho^{\otimes m}) &\leq \log[p + (1-p)2^{D_{\max}(\tau_m \Vert \rho^{\otimes m})}] \nonumber \\
    &= \log[1 + (1-p)(2^{D_{\max}(\tau_m \Vert \rho^{\otimes m})}-1)] \nonumber \\
    & =: \log(1 + x),
\end{align}
with the abbreviation $x = (1-p)(2^{D_{\max}(\tau_m \Vert \rho^{\otimes m})}-1)$.

Let us bound the value of $1-p$, which corresponds to the probability that a random permutation retains at least two sites inside of $R$. Fix two of these positions (there are $\binom{m}{2}$ of them), and at those two sites there are $m(m-1)$ possibilities as to which elements are assigned to them, and $(L-2)!$ assignments of the remaining ones. This counts every permutation at least once (as there might be more than two sites in $R$ which are retained) and therefore yields an upper bound on $1-p$ via
\begin{align}\label{eq:pbound}
    1-p &\leq \frac1{L!}\binom{m}{2}m(m-1)(L-2)!\nonumber \\
    &\leq \left[\frac{m(m-1)}{L}\right]^2.
\end{align}

\noindent \textbf{1c: Putting all bounds together.}
We are now in position to properly bound $P(\rho^{\otimes L},\Omega_{L,1})$. Using, in this order, Eqs.~\eqref{eq:entropyfidelity}, \eqref{eq:DrhoLOmegabound} and \eqref{eq:maxentbound}
\begin{align}
    P(\rho^{\otimes L},\Omega_{L,1})\leq \sqrt{1-2^{-\log(1+x)}} = \sqrt{\frac{x}{x+1}} \leq \sqrt{x}.
\end{align}
Inserting the definition of $x = (1-p)(2^{D_{\max}(\tau_m \Vert \rho^{\otimes m})}-1)$ and using the bound from Eq.~\eqref{eq:pbound} reveals
\begin{align}\label{eq:Lsystembound}
    P(\rho^{\otimes L},\Omega_{L,1})\leq \sqrt{x} \leq \frac{m(m-1)}{L}\sqrt{2^{D_{\max}(\tau_m \Vert \rho^{\otimes m})}-1}.
\end{align}
This concludes the first part. It remains to extend the $L$-site bound for a single copy of $\tau_m$ to an $N$-site bound and $k$ copies of $\tau_m$.

\noindent \textbf{Part 2: Extending the $L$-site bound to an $N$-site bound.}

In order to extend the bound for $L$ sites to $N$ sites, set $L=N-mk$, such that $L \geq N/2 \geq m$. Define for $1\leq j \leq k$ the CPTP map
\begin{align}
    \Xi_j(X_L) := \Sym_N[X_L \otimes \tau_m^{\otimes (j-1)} \otimes \rho^{\otimes(N-L-m(j-1))}]
\end{align}
that lifts $L$-site operators $X_L$ to $N$ sites by appending $j-1$ copies of $\tau_m$ and filling the remaining sites with i.i.d.~copies of $\rho$.
Importantly,
\begin{align}
    \Xi_j(\rho^{\otimes L}) &= \Sym_N[ \tau_m^{\otimes (j-1)} \otimes \rho^{\otimes(N-m(j-1))}] \nonumber\\
    &=\Omega_{N,j-1},
\end{align}
where in the first line we used that symmetrization allows us to rearrange the copies of $\rho$, and the second line just uses the definition of $\Omega_{N,k}$ in Eq.~\eqref{eq:OmegaNk}.
Second,
\begin{align}
    \Xi_j(\Omega_{L,1}) &= \Sym_N[ \Sym_{L}(\tau_m \otimes \rho^{\otimes(L-m)})\otimes \tau_m^{\otimes (j-1)} \nonumber \\
    & \hspace{11em}\otimes \rho^{\otimes(N-L-m(j-1))}] \nonumber \\
    &= \Sym_N[ \tau_m^{\otimes j} \otimes \rho^{\otimes(N-mj)}] \nonumber \\
    &=\Omega_{N,j},
\end{align}
since the inner symmetrization of the $L$ sites can be omitted due to the outer one over all $N$ sites.

Since the purified distance is contractive under CPTP maps, we have for all $j$
\begin{align}
    P(\Omega_{N,j}, \Omega_{N,j-1}) &= P(\Xi_j(\Omega_{L,1}),\Xi_j(\rho^{\otimes L})) \nonumber\\
    &\leq P(\Omega_{L,1},\rho^{\otimes L}) \nonumber \\
    &\!\!\!\!\overset{\eqref{eq:Lsystembound}}{\leq} \frac{m(m-1)}{L}\sqrt{2^{D_{\max}(\tau_m \Vert \rho^{\otimes m})}-1}.
\end{align}
Finally, we this bound together with the triangle inequality and $\rho^{\otimes N} = \Omega_{N,0}$:
\begin{align}
    P(\Omega_{N,k}, \rho^{\otimes N}) &\leq \sum_{j=1}^kP(\Omega_{N,j}, \Omega_{N,j-1}) \nonumber \\
    &\leq m(m-1)\sqrt{2^{D_{\max}(\tau_m \Vert \rho^{\otimes m})}-1} \frac{k}{L} \nonumber \\
    &\leq 2m(m-1)\sqrt{2^{D_{\max}(\tau_m \Vert \rho^{\otimes m})}-1} \frac{k}{N},
\end{align}
where we used $mk\leq N/2$, thus $L\geq N-mk\geq N/2$, which proves the claim.
\end{proof}

\section{Proof of exponential strong converse of LOCC entanglement cost}\label{app:cost_strong_converse}
We proof Theorem \ref{thm:sc}, by first proving a useful Lemma.
\begin{lemma}[LOCC sampling test]
\label{lem:em-sampling-test}
Fix a state \(\rho_{AB}\) and a product informationally complete POVM
\(Q=\{Q_z\}_{z\in\mathcal Z}\) on \(AB\) with \(K=|\mathcal Z|\) outcomes.
There is a constant \(\kappa>0\), depending only on \(Q\), with the
following property. For every integer \(1\le t\le n/2\) and every
\(\varepsilon>0\), there is an LOCC channel on \(A^nB^n\) with output
\begin{equation}
  \mathcal L_{n,t,\varepsilon}(\omega)
  = p\,\chi_1\otimes\Omega+(1-p)\,\chi_0\otimes \ketbra{0}{0}^{\otimes m}  .
  \label{eq:em-flagged-output}
\end{equation}
Here \(\chi_s=|s\rangle\langle s|_{C_A}\otimes |s\rangle\langle s|_{C_B}\)
is a shared classical flag, \(p\) is the acceptance probability, and
\(\Omega\) is the conditional state after measurement on $m=n-t$ pairs when
\(p>0\). Set
\begin{equation}
  \delta=2K\exp\!\left(-\frac{t\varepsilon^2}{2K^2}\right).
  \label{eq:em-delta}
\end{equation}
The channel has the following properties:
\begin{enumerate}
  \renewcommand{\labelenumi}{(\roman{enumi})}
  \item On input \(\rho^{\otimes n}\), the acceptance probability \(a\)
    satisfies \(1-a\le 2K\exp(-2t\varepsilon^2/K^2)\le\delta\), and the accepted state on \(A^mB^m\) is \(\rho^{\otimes m}\).
  \item For every input with \(p>0\), all pair marginals of \(\Omega\) are
    equal to a state \(\sigma\) satisfying
    \begin{equation}
      \|\sigma-\rho\|_1
      \le 2\kappa\left(\varepsilon+\frac{\delta}{p}\right).
      \label{eq:em-marginal-bound}
    \end{equation}
\end{enumerate}
\end{lemma}

\begin{proof}[Proof of Lemma~\ref{lem:em-sampling-test}]
For a state $\tau$, write \(p_\tau(z)=\operatorname{Tr}(Q_z\tau)\).
Since \(Q\) is informationally complete, the effects \(Q_z\) span the
real vector space of Hermitian operators on \(AB\). The frame operator
\(\mathcal S(X)=\sum_z\operatorname{Tr}(Q_zX)Q_z\) is invertible on this
space because \(\operatorname{Tr}(X\mathcal S(X))=\sum_z(\operatorname{Tr}(Q_zX))^2>0\)
for every nonzero Hermitian \(X\). The reconstruction operators
\(D_z=\mathcal S^{-1}(Q_z)\) thus give
\(\tau= \mathcal{S}^{-1}(\mathcal{S}(\tau)) = \sum_z p_\tau(z)D_z\) \cite{scott2006tight}.
Taking the trace norm of the difference of two such expansions gives
\begin{equation}
  \|\tau-\tau'\|_1
  \le \sum_{z\in\mathcal Z}|p_\tau(z)-p_{\tau'}(z)|\,\|D_z\|_1
  \le \kappa\|p_\tau-p_{\tau'}\|_1 ,
  \label{eq:em-tomography}
\end{equation}
where \(\kappa=\max_{z\in\mathcal Z}\|D_z\|_1\) and the norm on the
probability vectors is the \(\ell_1\) norm. 

Alice and Bob choose a uniform \(t\)-element subset \(S\) of
\([n]=\{1,\dots,n\}\) independently of the input. They measure \(Q\) on
the pairs indexed by \(S\) by performing the two local POVMs and exchanging
their outcomes. They accept if
\begin{equation}
  \|\widehat p_S-p_\rho\|_1\le\varepsilon ,
  \label{eq:em-pass}
\end{equation}
where \(\widehat p_S\) is the empirical distribution of the measured
outcomes. On acceptance they discard the measured pairs and apply a uniform common permutation to the unmeasured pairs. On rejection they discard the input and prepare $\ketbra{0}{0}^{\otimes m}$. They retain only
the shared accept/reject flag and the \(m\)-pair output. These operations
define the LOCC channel in \eqref{eq:em-flagged-output}. Averaging over the
permutation makes the accepted state \(\Omega\) invariant under joint
permutations of the pairs, so all its pair marginals agree.

On input $\rho^{\otimes n}$, conditional on the choice of $S$,
the $t$ measured outcomes are i.i.d.~with distribution $p_\rho$.
For each outcome $z$, two-sided Hoeffding's inequality applied to
the indicators of observing $z$ gives, for every $u>0$,
\begin{equation}
  \Pr\!\left(
    |\hat p_S(z)-p_\rho(z)|>u \,\middle|\, S
  \right)
  \le 2\exp(-2tu^2).
\end{equation}
If the test rejects, then some coordinate differs from $p_\rho(z)$
by more than $\varepsilon/K$. Taking a union bound over the $K$
outcomes at $u=\varepsilon/K$ and averaging over $S$ gives
\begin{equation}
  1-a \le 2K\exp\!\left(-\frac{2t\varepsilon^2}{K^2}\right).
\end{equation}
The unmeasured pairs are in state $\rho^{\otimes m}$ independently
of the measured outcomes. This proves (i).

For an arbitrary input $\omega$, let $Z^n=(Z_1,\ldots,Z_n)$ be the
outcome string of a hypothetical $Q$ measurement on all $n$ pairs.
The subset $S$ is drawn independently of $Z^n$. For any nonempty
$T\subseteq[n]$, let $\hat p_T$ denote the empirical distribution
of the outcomes indexed by $T$. Writing $\bar S=[n]\setminus S$, we have
$n\hat p_{[n]}=t\hat p_S+m\hat p_{\bar S}$, hence
\begin{equation}
  \hat p_S-\hat p_{\bar S}
  = \frac{n}{m}\bigl(\hat p_S-\hat p_{[n]}\bigr).
\end{equation}
Conditional on $Z^n$, the indicators of outcome $z$ form a fixed
population of zeros and ones. Hoeffding's inequality for sampling
without replacement [34] gives, for every $u>0$,
\[
  \Pr\!\left(
    |\hat p_S(z)-\hat p_{[n]}(z)|>u \,\middle|\, Z^n
  \right)
  \le 2\exp(-2tu^2).
\]
Since $m\ge n/2$, the event
$\|\hat p_S-\hat p_{\bar S}\|_1>\varepsilon$ implies
$|\hat p_S(z)-\hat p_{[n]}(z)|>\varepsilon/(2K)$ for some $z$.
Taking a union bound over the $K$ outcomes and averaging over $Z^n$
gives
\begin{equation}\label{eq:em-sampling-complement}
  \Pr\!\left(\|\hat p_S-\hat p_{\bar S}\|_1>\varepsilon\right)
  \le 2K\exp\!\left(-\frac{t\varepsilon^2}{2K^2}\right)
  = \delta.
\end{equation}

We want to use equation \eqref{eq:em-sampling-complement} to bound $\| p_\rho - p_\sigma \|_1$ from above. To do this, first note that the expectation value $ \mathbb{E}_{S,Z^n}[\widehat{p}_{\bar{S}} | \text{pass}] $ is equal to $p_\sigma$, because
\begin{align}
    &\mathbb{E}_{S,Z^n}[\widehat{p}_{\bar{S}} | \text{pass}]_k \\
    &= \frac{1}{n-t} \sum_{i_1,\dots,i_{n-t}} \Tr ( \Omega \; Q_{i_1} \otimes \dots Q_{i_{n-t}} ) (\sum_j \delta_{i_j,k}) \\
    &= \sum_{i_1} \Tr ( \Omega_1 Q_{i_1} \delta_{i_1,k} ) \\
    & = \Tr (\sigma Q_k ) = p_\sigma(k).
\end{align}
With this we can make the following estimates:
\begin{align}
    &\| p_\sigma - p_\rho \|_1 \\
    &= \|  \mathbb{E}_{S,Z^n}[\widehat{p}_{\bar{S}} | \text{pass}] - p_\rho \|_1 = \|  \mathbb{E}_{S,Z^n}[\widehat{p}_{\bar{S}} - p_\rho | \text{pass}] \|_1 \\
    &\le  \mathbb{E}_{S,Z^n}[ \| \widehat{p}_{\bar{S}} - p_\rho \|_1 | \text{pass}].
\end{align}
Denote the event $(\|\widehat p_S-\widehat p_{\bar{S}}\|_1 > \varepsilon)$ as $B$.  Then by using the triangle inequality we can further upper bound this as
\begin{align}
  &\mathbb{E} \left[ \| \widehat{p}_{\bar{S}} - p_\rho \|_1 | \text{pass} \right] \\
  &\le \mathbb{E}[ \| \widehat{p}_{\bar{S}} - p_S \|_1 + \| \widehat{p}_{S} - p_\rho \|_1  | \text{pass} ] \\
  & \le \varepsilon + \mathbb{E}[ \| \widehat{p}_{\bar{S}} - p_S \|_1 | \text{pass} ] \\
  &\le \varepsilon +  \; p(B | \text{pass})  \cdot 2 + (1 - p(B | \text{pass})  ) \cdot \varepsilon
  \\
  & \le \varepsilon + 2 \frac{p(B,\text{pass})}{p(\text{pass})} + \varepsilon \le 2 ( \varepsilon + \frac{\delta}{p} ).
\end{align}
Here, in the third line we used equation $\eqref{eq:em-pass}$ and in the fourth line we upper bounded $\|\widehat p_S-\widehat p_{\bar{S}}\|_1 $ by 2 if $B$ is fulfilled, and by $\varepsilon$ if not. In the last line we used Bayes' law and  equation \eqref{eq:em-sampling-complement}. Applying equation \eqref{eq:em-tomography} proves (ii) and therefore Lemma \ref{lem:em-sampling-test}.
\end{proof}
We are now able to prove the second main result of this paper, namely Theorem \ref{thm:sc}.
\begin{proof}
We start with a rate \(R<E_C(\rho)\) and want to show, that the fidelity of the prepared state and the target $\rho^{\otimes n}$ goes to 0 exponentially fast. Choose \(0<\lambda<1/2\) and
\(0<\nu<E_C(\rho)\) such that \((1-\lambda)(E_C(\rho)-\nu)>R\). Take the product of two
local informationally complete POVMs, and let \(K\) and \(\kappa\) be as in
Lemma~\ref{lem:em-sampling-test}. By continuity of the entanglement
cost \cite{winter}, choose a fixed \(\varepsilon>0\)
such that \(E_C(\sigma)\ge E_C(\rho)-\nu\) whenever
\(\|\sigma-\rho\|_1\le 4\kappa\varepsilon\).

For \(n\ge\lceil 1/\lambda\rceil\), take \(t=\lfloor\lambda n\rfloor\)
and \(m=n-t\ge(1-\lambda)n\) and apply Lemma~\ref{lem:em-sampling-test}
with these parameters. Let \(p\) be the acceptance probability of
\(\omega=\mathcal E_n(\Phi_M)\), where \(\log_2 M\le nR\).

Schmidt number is nonincreasing under postselected
LOCC~\cite{schmidt}, so \(\operatorname{SN}(\Omega)\le M\).
By Nielsen's theorem~\cite{nielsen1999conditions}, \(\Phi_M\) can be converted deterministically by LOCC to each pure state in the decomposition (all of them have Schmidt number less than or equal $\operatorname{SN}(\Omega)$). Sampling that decomposition with shared randomness gives a deterministic LOCC preparation of \(\Omega\).
Hence by monotonicity of the cost \(E_C(\Omega)\le E_C(\Phi_M)=\log_2 M\).

If \(p\ge\delta/\varepsilon\), then \eqref{eq:em-marginal-bound} gives
\(\|\sigma-\rho\|_1\le 4\kappa\varepsilon\) for the common pair marginal
\(\sigma\) of \(\Omega\). The choice of parameters then imply
\[
  \begin{aligned}
    nR &\ge\log_2 M\ge E_C(\Omega)\ge m E_C(\sigma)\\
       &\ge n(1-\lambda)(E_C(\rho)-\nu)>nR ,
  \end{aligned}
\]
a contradiction. Hence \(p<\delta/\varepsilon\), which also holds for
\(p=0\).

Apply the test to both states and keep only the flag. Monotonicity of
fidelity under this channel and \(1-a\le\delta\) give
\begin{align*}
  F(\omega,\rho^{\otimes n})
  &\le \bigl(\sqrt{pa}+\sqrt{(1-p)(1-a)}\bigr)^2 \\
  &\le 2p+2(1-a)
   \le 2(1+\varepsilon^{-1})\delta.
\end{align*}
Using \eqref{eq:em-delta} and \(t\ge\lambda n-1\) proves
\eqref{eq:sc} with
\[
  A_{\rho,R}=4K(1+\varepsilon^{-1})
          \exp\!\left(\frac{\varepsilon^2}{2K^2}\right),
  \qquad \gamma_{\rho,R}=\frac{\lambda\varepsilon^2}{2K^2}.
\]
For a sequence with \(\limsup_{n\to\infty} n^{-1}\log_2 M_n<E_C\), choose
\(R\) strictly between that limsup and \(E_C\). Then \(\log_2 M_n\le nR\)
for all sufficiently large \(n\), and the same exponential bound applies.

\end{proof}

\end{document}